\documentclass[lettersize,journal]{IEEEtran}
\usepackage{amsmath,amsfonts}
\usepackage{algorithmic}
\usepackage{algorithm}
\usepackage{array}
\usepackage[caption=false,font=normalsize,labelfont=sf,textfont=sf]{subfig}
\usepackage{textcomp}
\usepackage{stfloats}
\usepackage{url}
\usepackage{verbatim}
\usepackage{graphicx}
\usepackage{cite}
\begin{document}

\title{Design and training of error-robust large-scale AI models for zero-touch deployment on photonic tensor train accelerators}

\author{Anferney Walther,
Mat\v{e}j Hejda,
Thomas Van Vaerenbergh,
Fabian B\"ohm

\thanks{Anferney Walther and Fabian B\"ohm are with HPE Labs, Hewlett Packard Enterprise, 71034 B\"oblingen, Germany.}
\thanks{Mat\v{e}j Hejda and Thomas Van Vaerenbergh are with HPE Labs, Hewlett Packard Enterprise, 1831 Diegem, Belgium.}
}



\maketitle

\begin{abstract}

Photonic tensor train AI accelerators promise to reduce the energy demand and computation cost of inference for AI models. However, hardware non-idealities introduce errors that significantly deteriorate model accuracy when deployed on photonic accelerators, especially for large models. While errors can be partly mitigated by characterizing all non-idealities, this requires time- and cost-intensive calibration for each individual accelerator chip. We demonstrate a digital twin framework for training error-robust AI models in a hardware-aware way for zero-touch deployment, i.e., without individual chip calibration. For machine vision tasks assuming typical non-idealities, we demonstrate in simulation tensor train models corresponding to multilayer perceptrons with up to 1.3 million parameters deployed on photonic accelerators without any calibration. For Fashion-MNIST, 90\% of simulated photonic chips achieve an accuracy within 2 percentage points of the corresponding model running on a digital computer. 
\end{abstract}


\section{Introduction}

\IEEEPARstart{A}{rtificial} intelligence (AI) is a key enabling technology of modern information processing, yet can be resource-intensive to run on digital computers. Data centers running AI models can consume energy equivalent to that of a small city for training and inference \cite{STR19, DOD22, WAN23, LUC23}, while power demand and latency can also be prohibitive for AI deployment in power-constrained real-time edge-computing systems, e.g., for autonomous vehicle control \cite{DIC23,WAN26}. This significant resource demand is primarily linked to dense matrix multiplication operations, which have become a computational bottleneck for AI models in conventional compute hardware, such as CPUs and GPUs \cite{KIM24, CON14}. Photonic AI accelerators have recently emerged as an alternative computing paradigm. Such accelerators contain photonic matrix multiply units (MMUs), where matrix multiplications are performed through interference of analog optical signals. By exploiting the fast modulation speed, frequency division multiplexing capabilities and low losses of optical signals, photonic AI accelerators promise computation that is potentially orders of magnitudes faster and more energy efficient than conventional digital AI accelerators \cite{NIN24,NEC26,XIA26, xiao_2021}. Tensorized optical neural networks (TONNs) have been proposed as an architecture for realizing photonic accelerators for large AI models with integrated photonic circuits \cite{xiao_2021}. TONNs employ tensor train decomposition, where large matrices representing linear layers in AI models are instead expressed as products of smaller tensors. This allows TONNs to implement large linear layers as a chain of smaller photonic MMUs, with the entire computation occurring in one shot in the optical domain. Tensor train and other decomposition techniques are crucial \cite{VOR25}, as integrated photonic MMUs are physically limited in the sizes of the matrices that they can implement with a single MMU. Compared to conventional tiling-based decomposition, where large matrices are divided into smaller submatrices and distributed to parallel MMUs, TONNs improve energy efficiency and latency by reducing frequent analog-digital conversions and aggregation of intermediate results in memory\cite{xiao_2021}. Moreover, as tensor decomposition can exploit correlations to reduce the number of model parameters by orders of magnitude, TONNs require fewer hardware components compared to tiling-based architectures while achieving comparable levels of accuracy \cite{xiao_2021, xiao_2025}. 

However, deploying AI models on TONNs is challenging due to errors induced by hardware non-idealities, such as fabrication tolerances, electronic noise and signal quantization. Photonic MMUs typically implement the parameters of AI models with circuits (e.g., rectangular Clements Mach-Zehnder interferometer (MZI) meshes or crossbar arrays \cite{clements_2016, giamougiannis_2023}) consisting of phase shifters (PS) and directional couplers (DC). Due to the analog nature of the computation, non-idealities in these components lead to deviations of the parameters realized by the photonic MMU from those of the original AI model \cite{XIN23,XIA26}. Especially for large models with many parameters, these deviations accumulate and drastically reduce the accuracy of AI models. On et al. have shown that variations in phase shifter phases and directional coupler splitting ratio lead to a considerable drop in accuracy for TONNs implementing multilayer perceptrons \cite{on_2021}. Xiao et al. have similarly shown that phase variations, device-crosstalk and signal quantization can reduce the accuracy of multimodal fusion networks deployed on TONNs \cite{xiao_2025}. Moreover, they have demonstrated hardware-aware off-chip and on-chip training that can partly mitigate accuracy degradation. Such methods have been widely studied for photonic AI accelerators \cite{MUR94, HUG18, MOU22, PAI23, BUC23, KOS26}, where non-idealities are incorporated into the objective function during training (off-chip training) or models are directly trained on the photonic hardware (on-chip training). While on-chip training has been shown to yield the best performance for TONNs \cite{xiao_2025}, it requires time-intensive re-training for each individual accelerator chip and provides limited general error-robustness when deploying a model on another device. Similar to zero-touch deployment in large computing infrastructure, it is often more desirable to train models once and then automatically deploy them on multiple TONN chips without requiring individual fine-tuning \cite{KOS26}. Moreover, prior research of non-idealities in TONNs (i) does not consider the joint effect of different non-idealities in photonic hardware, (ii) is limited to a few specific model architectures and (iii) only considers non-idealities of Clements MZI mesh MMUs. As a consequence, there is still a more general lack of understanding of how the architecture of AI models and photonic MMUs affect accuracy when deployed on TONNs.

In this work, we systematically investigate AI model accuracy when deployed on TONNs with the aim of developing error-robust models that are zero-touch deployable. To achieve this, we employ a digital twin framework that enables circuit-level simulation of TONNs for different photonic MMU architectures, and that models the joint effect of non-idealities of all circuit components. The framework maps tensor train AI models to TONNs and performs hardware-aware fine-tuning of model parameters in the presence of a broad distribution of hardware non-idealities to enhance general error-robustness. When comparing photonic MMU architectures, we find that TONNs using MZI crossbar arrays are significantly more robust than TONNs using Clements MZI meshes. Moreover, we identify the number of hidden layers, learning rate and batch size to be dominant parameters that affect model robustness. For TONNs based on MZI crossbar arrays, we find that suitable choices of these parameters and the use of hardware-aware fine-tuning result in error-robust zero-touch deployable models. We demonstrate in simulations large-scale tensor train models trained on MNIST and fashion-MNIST datasets that maintain model accuracy when deployed on TONNs, with 90\% of photonic accelerator devices achieving accuracy within no more than $\sim$2\ percentage points of models running on a digital computer.

\section{Background}

\begin{figure*}[!t]
  \centering
  \includegraphics[width=\textwidth]{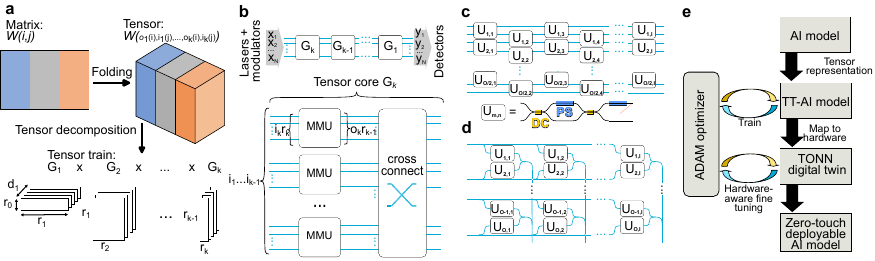}
  \caption{(a) Representation of a matrix $W$ as a tensor train $G_1\times ...\times G_k$ through tensor decomposition. (b) TONN architecture to perform matrix-vector operations in the optical domain. Input signals $x_i$ are generated from a set of lasers and modulators, pass through photonic circuits that implement multiplication with a tensor core and outputs $y_i$ are detected by a set of photodectectors. Photonic circuits to implement photonic tensor cores are formed from parallel photonic MMUs and cross connects. (c,d) Architectures for a Clements MZI mesh (c) and an MZI crossbar array (d) to implement a photonic MMU with arrays of Mach-Zehnder interferometers $U_{i,j}$. (e) End-to-end flow for training AI models that are zero-touch deployable on TONNs.}
  \label{fig1}
\end{figure*}

\subsection{Tensorized Optical Neural Networks}

As shown in Fig.\ref{fig1}a, TONNs use tensor train decomposition to represent large weight matrices of linear neural network layers as sequences of smaller tensors, called tensor cores \cite{xiao_2021}. During tensor train decomposition of a weight matrix $W(m,n) \in \mathbb{R}^{O \times I}$, the output and input dimensions are initially factorized into $k$ factors, $O=O_1O_2\cdots O_k$ and $I=I_1I_2\cdots I_k$. The matrix $W(m,n)$ is then reshaped into a tensor $W(o_1, i_1, ..., o_k, i_k) \in \mathbb{R}^{O_1 \times I_1 \times ... \times O_k \times I_k}$ of order $k$, whose $j$th slice combines one output and one input, with $d_j=O_jI_j$. Tensor train decomposition is then applied \cite{oseledets_2011}, which approximates the tensor as a product of $k$ tensor cores $G_l \in \mathbb{R}^{r_{l-1} \times D_l \times r_l}$ of order three
\begin{equation}
W(d_1, ..., d_k) \approx \prod_l^k G_l(r_{l-1},d_l,r_l) \ .
\label{eq_ttrep}
\end{equation}
Here, $r_l$ is the tensor rank. By definition, $r_0$ and $r_k$ are equal to 1, whereas the remaining tensor ranks are free parameters. Notably, tensor train decomposition reduces the number of parameters of the full tensor from $\prod_l^kD_l$ to $\sum_l^kr_{l-1}D_lr_l$ through truncation. The tensor train representation is only exact when the selected tensor ranks are sufficiently large, whereas smaller ranks generally introduce an increasing approximation error.
 
Using the tensor train representation in \eqref{eq_ttrep}, matrix vector multiplications $y=Wx$ are approximated by sequentially contracting $x$ with the tensor cores. As shown in Fig.\ref{fig1}b, TONNs realize this contraction with sequentially coupled photonic MMUs, where the input signal $x$ is first generated through a set of lasers and optical modulators and then injected into the photonic MMUs. Here, each tensor core is flattened into a matrix and mapped to the MMUs by separating $d_j$ back into indices $o_j$ and $i_j$, yielding a matrix of shape $(r_{j-1}o_j)\times(i_jr_j)$. The input vector $x(i_1,\ldots,i_k)$ is factorized and reshaped into a matrix of dimension $(i_k r_k)\times(i_1\ldots i_{{k-1}})$ to match the dimensions of the right-hand tensor core matrix in \eqref{eq_ttrep}. Tensor contractions are then performed as a sequence of matrix-matrix multiplications. The first matrix-matrix operation multiplies the matrix of the right-hand side tensor core $G_k$ with $x$. As photonic MMUs implement matrix-vector rather than matrix-matrix multiplication, the columns of the input matrix $x$ are multiplied with $i_1\ldots i_{k-1}$ parallel identical photonic MMUs that each implement the flattened matrix of the tensor core. The output of the photonic MMUs has shape $(r_{k-1}o_k)\times(i_1\cdots i_{k-1})$, which is incompatible with the input dimension of the next tensor core $(r_{k-2}o_{k-1})\times(i_{k-1}r_{k-1})$. The outputs are therefore permuted using passive optical cross-connects, which reroute the signals to yield a shape $(i_{k-1}r_{k-1})\times(i_1\cdots i_{k-2}o_k)$. The output is then injected into the MMUs for the next tensor core. The sequence of alternating photonic MMUs and cross-connects continues until the final tensor core $G_1$, in which no further cross-connects are required, yielding the result of the matrix-vector multiplication $y$ that is detected by a set of photodetectors. In TONNs, subsequent layers of deep neural networks can be represented by sequences of such optical matrix vector multiplications, such that an entire linear layer is computed in one shot in the optical domain. Results are then converted to digital data and aggregated in memory. Activation functions can be applied using digital compute units.

\subsection{TONN circuit simulation under realistic non-idealities}

To evaluate the performance of AI models deployed on TONNs under realistic non-idealities, we perform circuit simulations using a PyTorch-based digital twin framework. The framework simulates the steady-state optical signal transmission through TONN circuits using transfer matrices. For the TONN circuit in Fig.\ref{fig1}b, inputs $x_i$ entering the circuit are encoded in the amplitudes of the optical signals and outputs $y_i$ are extracted from the amplitude and phase of the optical signals exiting the circuit. Signal transmission through each tensor core is modeled as a sequence of transfer matrices for the photonic MMUs and the photonic cross-connects. Photonic cross-connects are described by a permutation matrix. For the photonic MMUs, transfer matrices are constructed from 2x2 port directional couplers, described by the transfer matrix
\begin{equation}
    U_{DC} = 
    \begin{pmatrix}
    \sqrt{1-\kappa} & -i\sqrt{\kappa} \\
    -i\sqrt{\kappa} & \sqrt{1-\kappa}
    \end{pmatrix} \ ,
\end{equation}
and from phase shifters, described by the transfer matrix
\begin{equation}
    U_{PS} = 
    \begin{pmatrix}
    e^{i\phi} & 0 \\
    0 & 1
    \end{pmatrix} \ .
\end{equation}
Directional couplers split and combine optical signals with a power splitting ratio $\kappa$, whereas phase shifters shift the optical phase of a signal by an angle of $\phi$. As shown in Fig.\ref{fig1}c, a Mach-Zehnder interferometer is a 2x2 port device, whose transfer matrix $U_{m,n}$ describes a series of two phase shifters with phases $\phi_{m,n}$ and $\theta_{m,n}$, as well as two directional couplers with $\kappa =\frac{1}{2}$. We consider photonic MMU architectures based on rectangular Clements MZI meshes \cite{clements_2016} and MZI crossbar arrays \cite{giamougiannis_2023}. Fig.\ref{fig1}c shows the circuit schematic for an Clements MZI mesh, where an arbitrary complex-valued unitary matrix $W \in \mathbb{C}^{N \times N}$ is implemented with an $N \times (N-1)/2$ array of Mach-Zehnder interferometers arranged in a checkerboard pattern followed by a column of $N$ additional phase shifters. By selecting $\phi_{m,n}$ and $\theta_{m,n}$, the Clements MZI mesh can be configured to represent a specific unitary matrix \cite{Perez-Lopez2020_AOP}. Fig.\ref{fig1}d shows the circuit schematic for an MZI crossbar array, where an arbitrary real-valued matrix $W \in \mathbb{R}^{R \times C}$ is represented using a crossbar array of waveguides with $R$ rows and $C$ columns. Input signals are applied to the rows of the crossbar array and evenly distributed among the columns at the cross points through a set of directional couplers. At each cross point is a Mach-Zehnder interferometer operated as a 1-port device (by excluding the lower input and output port in Fig.\ref{fig1}c) with the transfer function $U_{m,n} = e^{i\theta_{m,n}}\sin{\phi_{m,n}}$. The absolute value of the matrix weight $W_{m,n}$ at column $m$ and row $n$ is encoded by $\phi_{m,n} = \arcsin{\left|W_{m,n}\right|}$ and its sign is encoded by $\theta_{m,n}=\{0,\pi\}$.

To account for hardware non-idealities in the photonic MMUs, the transfer matrices of each directional coupler and phase shifter in the circuit include coupling ratios $\kappa'$ and phase shifts $\phi'$ that model stochastic variations caused by noise, process variations and signal quantization. Here, we differentiate between cycle-to-cycle variations and device-to-device variations. Cycle-to-cycle variations change dynamically for every circuit operation and are linked to time-dependent stochastic fluctuations, such as electronic noise. Device-to-device variations are linked to systematic and stochastic process variations during device fabrication and are static for every circuit operation, but will differ between devices \cite{XIN23}. $\phi'$ is modeled as a cycle-to-cycle variation with
\begin{align}
    \phi'(\phi)&= Q_b(\phi) + \mathcal{N}(0, \sigma^2_\phi) \label{nonid_phi} \\
    Q_b(\phi) &= \mathrm{round}\left(\frac{(\phi\ \mathrm{mod}\ 2\pi )\   2^b}{2\pi}\right) \frac{2\pi}{2^b} \ .
\end{align}

\begin{table}[!t]
  \begin{center}
  \caption{Ranges from literature survey and simulation baseline values for non-idealities in directional couplers and phase shifters.}
  \label{tab1}
  \begin{tabular}{lcc}
    \textbf{Non-ideality} & \textbf{Literature range} & \textbf{Simulation baseline}  \\
    \hline
    Splitting ratio imbalance ($|\mu_\kappa|$) & $[0.01,\,0.035]$ & $0.02$   \\
    Splitting ratio variations ($\sigma_\kappa$) & $[0.01,\,0.03]$ & $0.02$  \\
    Phase variations ($\sigma_\phi$) & $[0.01,\,0.05]\,\mathrm{rad}$ & $0.03\,\mathrm{rad}$  \\
    Phase resolution ($b$) & $4$--$7\,\mathrm{bit}$ & $6\,\mathrm{bit}$  \\
    \hline
  \end{tabular}
  \end{center}
\end{table}

Here, variations caused by electronic noise from the digital-analog converter and driver electronics are modeled as a Gaussian distribution with zero mean and a standard deviation $\sigma_\phi$. Additionally, we consider quantization of the phase by the digital-analog converter with a bit resolution $b$. $\kappa'$ is modeled as device-to-device variations with
\begin{equation}
    \kappa'(\kappa)= \kappa + 2 \sqrt{\kappa(1-\kappa)} \mathcal{N}(\pm |\mu_\kappa|,\sigma_\kappa^2) \ .
    \label{nonid_kappa}
\end{equation}
Variations caused by differences in device geometry due to fabrication tolerances are modeled by a Gaussian distribution with a mean $\mu_\kappa$ and a standard deviation $\sigma_\kappa$ \cite{XIN23}. $|\mu_\kappa|$ models a global offset in the splitting ratio across all directional couplers in a circuit, whereas $\sigma_\kappa$ models variations between individual couplers. The sign of $|\mu_\kappa|$ can differ between photonic circuits and is randomly sampled from a discrete uniform distribution $\mathcal{U}\{-1,1\}$. $|\mu_\kappa|$ and $\sigma_\kappa$ denote variations for a fixed power splitting ratio of $\kappa=\frac{1}{2}$. In a first order approximation, the magnitude of variations in $\kappa$ scales as $2\sqrt{\kappa(1-\kappa)}$ with the splitting ratio (see supplementary materials). For the values of $|\mu_\kappa|$, $\sigma_\kappa$, $\sigma_\phi$ and $b$, we use values based on a literature survey for devices fabricated in silicon photonics, which are summarized in Table \ref{tab1}. For the splitting ratio of 50:50 directional couplers with straight and bent geometries, values for imbalance and device-to-device variations have been reported within a range of $|\mu_\kappa|=\left[0.01, 0.035\right]$ and $\sigma_\kappa=\left[0.01,0.03\right]$ respectively \cite{MIK14,SAE24}. For Cycle-to-cycle phase variations, values for thermo-optic phase shifters have been reported to be in the range of $\sigma_\phi = \left[0.01,0.05\right]\mathrm{rad}$ \cite{MAR25,DIT25}. For the phase quantization, Mach-Zehnder modulators have been reported that achieve an effective bit resolution within a range of 4 to 7 bit \cite{YUA23}. For simulations, we select typical device baseline values listed in Tab.\ref{tab1} that are an approximate average of these literature ranges.

\subsection{Hardware-aware training of zero-touch deployable AI models}

To train AI models that are robust to hardware non-idealities in TONNs, we employ the end-to-end flow shown in Fig.\ref{fig1}e. AI models are initially expressed as tensor train (TT) AI models by representing linear layers with the tensor train representation in \eqref{eq_ttrep}. For each layer, the number of tensor cores $k$ and the rank of the tensor cores $r_k$ are chosen appropriately. For a set of input data $X_{\mathrm{train}}$ divided into batches of sizes $N_\mathrm{batch, train}$, the model is then trained with backpropagation using the Adam optimizer with the learning rate $\eta_\mathrm{train}$. Instead of training the modes before transformation to a TT AI model, the tensor train parameters are instead trained directly. This has the advantage of circumventing errors caused by truncation during decomposition, resulting in improved accuracy of the TT AI model. The trained TT AI model is then mapped to a TONN. For each layer, tensor cores are flattened into matrices and mapped to photonic MMUs, with model parameters converted to the phases $\phi_{m,n}$ and $\theta_{m,n}$ of the Mach-Zehnder modulators. For photonic MMUs based on the Clements architecture, matrices are first decomposed into a product of a diagonal matrix and two unitary matrices using SVD decomposition, such that they can be implemented using a series of Clements MZI meshes \cite{shen_2017}. As Clements MZI meshes can only implement square matrices due to their unitary nature, all matrices are padded with zeros and reshaped into a square form. To account for hardware non-idealities, variations in phases and splitting ratios for all phase shifters and directional couplers in the photonic MMUs are generated according to \eqref{nonid_phi} and \eqref{nonid_kappa}. The permutation matrices of the photonic cross connects are generated according to the dimensions of each tensor core. Finally, the individual transfer matrices are assembled into a global transfer matrix for each linear layer of the AI model. 

Using the digital twin framework described in the previous section, AI model accuracy can be evaluated for a TONN under hardware non-idealities. Here, device-to-device variations are initially randomly sampled for each simulated TONN chip and remain static during evaluation. Cycle-to-cycle variations are resampled and global transfer matrices are reconstructed after each input data batch. Additionally, the simulation framework allows for hardware-aware fine-tuning (HAFT) of the model by optimizing the Mach Zehnder interferometer phases ($\phi_{m,n}$, $\theta_{m,n}$). Fine-tuning is performed using backpropagation with the Adam optimizer on a validation dataset $X_\mathrm{valid}$ with batch size $N_\mathrm{batch,HAFT}$ and learning rate $\eta_\mathrm{HAFT}$. To incorporate hardware non-idealities during fine-tuning, evaluation during forward and backward passes of each backpropagation step includes variations according to \eqref{nonid_phi} and \eqref{nonid_kappa}. Here, cycle-to-cycle variations are resampled for each training data batch. The effectiveness of incorporating variations of training to mitigate variations in phases and splitting ratios has been previously demonstrated for photonic MMCs \cite{KOS26}. In addition, to enhance the robustness of the model when deployed on different TONN chips, device-to-device variations are resampled after each training epoch.

\section{Results}

For the design of error-robust AI models that are zero-touch deployable on TONNs, we consider the effects of (A) AI model architecture, (B) training hyperparameters and (C) hardware-aware fine-tuning on model robustness in computer vision workloads. In the following, we study the accuracy of tensorized multilayer perceptrons (MLPs) for the MNIST and fashion-MNIST \cite{Xiao2017_X_FMNIST} datasets. MNIST images are center-cropped to 16 by 16 pixels, and fashion-MNIST images are zero-padded to 32 by 32 pixels. The tensor train MLPs comprise hidden layers followed by an output layer, with ReLU activation functions applied after each hidden layer. The output layer produces one logit per class and training is performed with the Adam optimizer using cross-entropy loss.

\subsection{Influence of AI model architecture}
\begin{figure*}[ht]
  \centering
  \includegraphics[width=\textwidth]{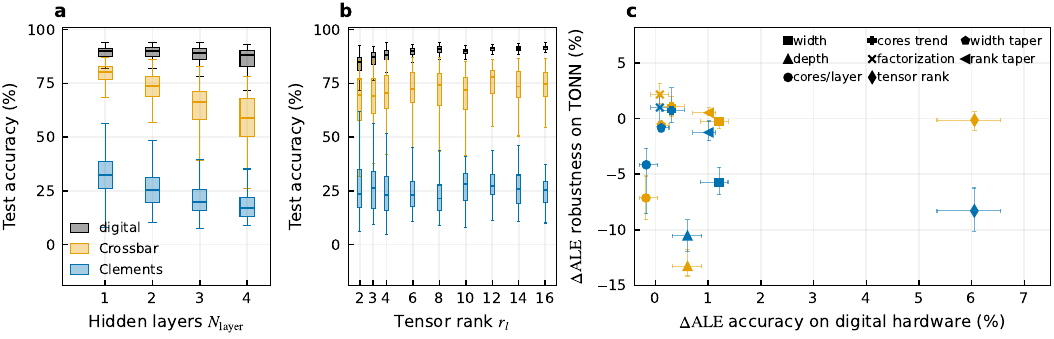}
  \caption{(a,b) Test accuracy of 1200 models trained on MNIST as a function of the number of hidden layers (a) and the tensor rank (b) when deployed on digital hardware (black), as well as MZI crossbar array (orange) and Clements MZI mesh (blue) TONNs. (c) Effect of increasing architecture parameters on model robustness on TONNs with Clements MZI mesh and crossbar array-based MMUs, as well as accuracy on digital hardware quantified by the change in accumulated local effect $\Delta \mathrm{ALE}$.}
  \label{fig2}
\end{figure*}
To study the influence of model architecture on robustness, we generate and train 1200 different models that span a large design space of tensor train MLPs for classification of the MNIST dataset. Specifically, we evaluate the model accuracy, i.e., the prediction accuracy of the TT AI model, and the model robustness, i.e., the loss in accuracy when the model is deployed on a TONN under hardware non-idealities. For the architecture design parameters, we consider the number of hidden layers $N_\mathrm{layer} \in \{1,2,3,4\}$, the width of the first hidden layer $w_\mathrm{layer} \in \{64,128,256,512\}$ and the tensor rank of all tensor cores in the first layer $r \in \{2,3,4,6,8,10,12,14,16\}$. Moreover, we consider architectures where the layer width and the rank increase/decrease linearly with each layer with the width taper factor $t_\mathrm{width} \in \{0.5,1.0,2.0\}$ and the rank taper factor $t_\mathrm{t_\mathrm{r}} \in \{0.5,1.0,2.0\}$. For each combination of $N_\mathrm{layer}$ and $r$, 33 models are then generated by randomly sampling $w_\mathrm{layer}$, $t_\mathrm{r}$, $t_\mathrm{layer}$ and the possible factorizations $d_1, \ldots ,d_k$ for each layer. During generation, models are rejected if (i) their tensor cores cannot be mapped to photonic MMU that are smaller than $32\times 32$, (ii) they contain fewer than 500 parameters or (iii) they are duplicates of a previously generated model. This results in tensor train MLPs that have between 500 and 8,272 parameters. The equivalent MLPs without tensor train representation have between 17,024 and 999,624 parameters. The TONNs contain MMUs with sizes between $12\times12$ and $32\times32$. All models are then trained in their tensor train representation on the MNIST dataset with a learning rate of $\eta=10^{-3}$ and a batch size $N_\mathrm{batch,train}=128$ and mapped to TONNs. Hardware-aware fine-tuning is not applied to isolate the effect of model architecture on accuracy.

Fig.\ref{fig2}a shows the test accuracy as a function of $N_\mathrm{layer}$ and compares models deployed on a digital computer to models deployed on TONNs with photonic MMUs using MZI crossbar arrays and Clements MZI meshes. For TONNs, we report the average accuracy for each model over 10 different randomly sampled chips. We find that model accuracy on digital hardware is mostly unaffected by the number of layers and remains at a median accuracy of around 90 percent. Comparable state-of-the-art tensor train MLPs can achieve a test accuracy of up to 98.2 percent \cite{novikov_2015}. Models deployed on TONNs with MZI crossbar array MMUs exhibit a significant drop in accuracy as the number of layers increases. Compared to the models on digital hardware, median accuracy drops by $\sim$10 percentage points for a single hidden layer and by $\sim$29 percent percentage points for four hidden layers. This progressive accuracy degradation is likely linked to the increased accumulation of errors along the layers of deeper neural networks. The same trend can be observed for TONNs with Clement MZI mesh MMUs. Notably, we observe a significantly larger overall drop in accuracy compared to TONNs with MZI crossbar array MMUs. Compared to the models on digital hardware, median accuracy drops by $\sim$58 percentage points for a single hidden layer and by around $\sim$71 percentage points for four hidden layers. Fig.\ref{fig2}b shows test accuracy as a function of the tensor rank for the different types of hardware. For models deployed on digital hardware, accuracy tends to increase with larger tensor ranks. For $r=2$, models reach a median accuracy of $\sim$85 percent, whereas models with $r>8$ reach a median accuracy of $\sim$91 percent. This decrease in accuracy at lower ranks is linked with increased truncation, where models contain fewer parameters and are thus less expressive. We observe a similar trend for MZI crossbar array MMUs, where accuracy increases from $\sim$69 percent for $r=2$ to 75 percent for $r=16$. Across all tensor ranks, hardware non-idealities result in a drop in accuracy by approximately 13 to 18 percentage points. For Clements MZI mesh MMUs, median test accuracy does not exhibit a clear correlation with the tensor rank and lies between $\sim$21 percent and $\sim$28 percent, resulting in an overall median drop in accuracy of 60-68 percentage points compared to the models deployed on digital hardware. The worse performance of the Clements MZI mesh MMUs is in line with previous reports of matrix fidelity \cite{giamougiannis_2023}. It may correlate with the fact that any component or programming errors in multiport interferometers propagate more easily across several matrix entries of the MMU weight matrix, whereas a deviation in a single phase shifter within a photonic crossbar node mainly influences only the weight matrix entry controlled by that node. 


To better quantify the conditional effect of each design parameter on accuracy and robustness, we measure their effect using the accumulated local effect (ALE) to estimate the relative change in model performance when incrementing the value of a parameter \cite{APL20}. We employ a surrogate randomized tree regressor model trained on all 1200 models to predict model accuracy as a function of model parameters. Using this model, ALE curves are computed for each parameter when considering the accuracy of the model on digital hardware (accuracy) and the accuracy loss when deployed on TONNs (robustness) as performance metrics (additional details are provided in the supplementary materials). We then estimate the impact of each parameter on these metrics by considering the difference between maximum and minimum $\Delta \mathrm{ALE}$ of the ALE curves when increasing the parameter, where a positive value of $\Delta \mathrm{ALE}$ indicates an improvement. Fig.\ref{fig2}c shows the joint $\Delta \mathrm{ALE}$ for the accuracy and the robustness when deployed on TONNs with Clements MZI meshes (blue) and MZI crossbar arrays (orange). For model accuracy, we find that increasing the tensor rank has the largest influence, with up to 6 percentage points improved accuracy. Increasing layer width, rank taper and the number of layers result in an accuracy improvement by up to $\sim$1 percentage points, showing a slight correlation of improved accuracy with deeper models, increasingly wider layers and increasing tensor ranks. Other parameters appear to have only negligible effects on model accuracy. When considering robustness, we find that the number of hidden layers (depth) has the largest impact with a $\sim$14 (crossbar) and $\sim$12 (Clements) percentage points decrease in robustness. The number of tensor cores per layer similarly leads to a decrease in robustness with $\sim$-8 (crossbar) and $\sim$-4 (Clements) percentage points respectively. This is in line with the observation in Fig.\ref{fig2}a that a larger number of subsequent MMUs leads to a larger accumulation of errors. Notably, the layer width leads to a decrease in robustness for Clements MZI meshes ($\sim$-5 percentage points), while it does not affect robustness of MZI crossbar arrays. Overall, the results in Fig.\ref{fig2} infer that more robust models for TONNs can be designed by choosing shallower networks with tensor ranks larger than $r=8$ and few tensor cores per layer. Moreover, our findings reveal that photonic MMUs based on MZI crossbar arrays provide significantly higher error-robustness compared to Clements MZI mesh MMUs.

\subsection{Influence of training hyperparameters}
\begin{figure}[!t]
  \centering
  \includegraphics[width=\columnwidth]{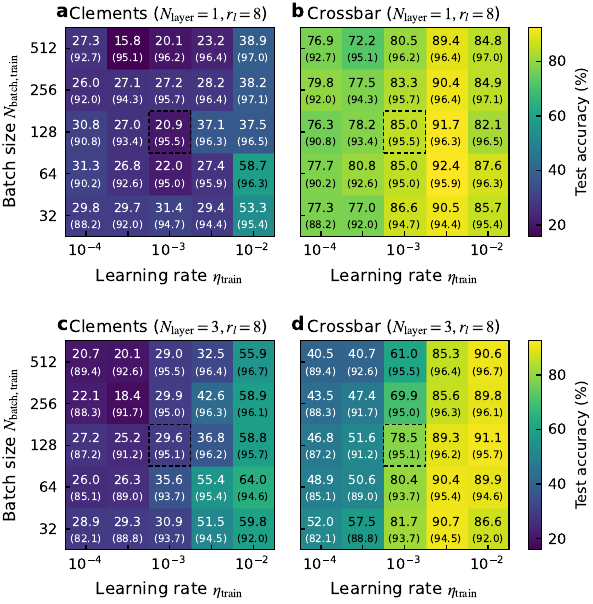}
  \caption{Effect of learning rate and batch size on accuracy for a single-layer (a,b) and a three-layer (c,d) MLP trained on MNIST when deployed on TONNs using Clements MZI mesh MMUs (a,c) and MZI crossbar array MMUs (b,d). Numbers in brackets denote the respective accuracy of the model when deployed on digital hardware. The dashed outline highlights the parameters used for training in Fig.\ref{fig2}.}
  \label{fig3}
\end{figure}
\begin{figure*}[!t]
  \centering
  \includegraphics[width=\textwidth]{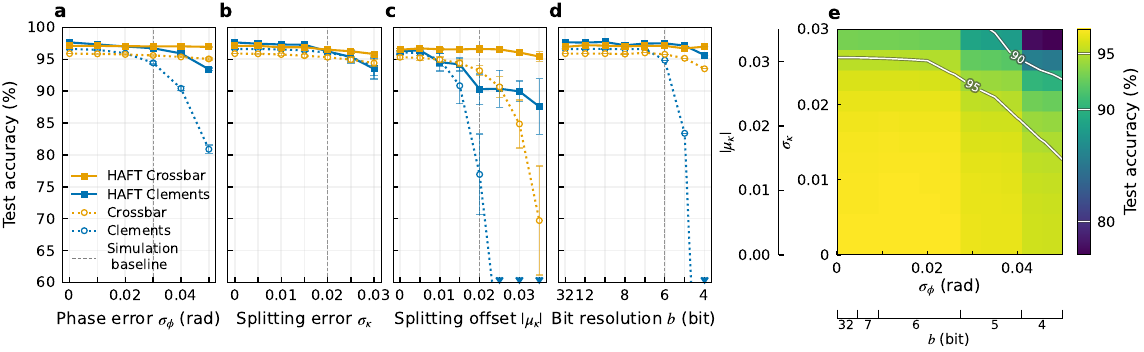}
  \caption{(a-d) Effect of isolated non-idealities on accuracy of a single-layer MLP trained on MNIST when deployed on TONNs using Clements MZI mesh MMUs (blue) and MZI crossbar array (orange) MMUs, for $\sigma_\phi$ (a), $\sigma_\kappa$ (b), $|\mu_\kappa|$ (c) and $b$ (d). Accuracy is measured for the model before (dotted lines) and after (solid lines) applying HAFT. Dashed lines denote simulation baseline values for non-idealities from Tab.\ref{tab1}. (e) Accuracy of the same model with HAFT using literature-level non-idealities under different values for $\sigma_\phi$, $\sigma_\kappa$, $|\mu_\kappa|$ and $b$. Here, $(\sigma_\kappa, |\mu_\kappa|)$ and $(\sigma_\phi, b)$ are swept as pairs.}
  \label{fig4}
\end{figure*}

As shown in Fig.\ref{fig2}a and b, none of the models deployed on TONNs achieve the same accuracy as on digital hardware, which necessitates additional strategies to enhance error-robustness. In the following, we consider the impact of optimizing the training hyperparameters. Previous studies have shown that the learning rate and training batch size can affect the robustness of AI models \cite{FAG23,KAU23}. In Fig.\ref{fig3}, we evaluate model accuracy when scanning learning rate and batch size. Here, we select two representative models out of the 1200 models in Fig.\ref{fig2}. The first model has a single hidden layer of width $w_\mathrm{layer}=512$. The number of parameters is 4,860, while a corresponding MLP without tensor train representation has 136,192 parameters. The hidden layer is expressed by a tensor train with 6 cores and with a rank of $r=8$, while the output layer has a tensor rank of $r=16$ with 9 tensor cores. As in the previous section, hardware-aware fine-tuning is not applied. The model achieves a test accuracy of 95.1 percent on digital hardware and 85 percent (MZI crossbar array) and 20.9 percent (Clements MZI mesh) respectively on TONNs. The test accuracy on digital hardware is slightly lower compared to state-of-the-art MLPs at 98.2 percent \cite{novikov_2015} The second model has three hidden layers of width $w_\mathrm{layer1}=128$, $w_\mathrm{layer2}=64$ and $w_\mathrm{layer3}=32$. The model has 4,144 parameters, which corresponds to an MLP without tensor train representation with 43,328 parameters. All layers have a tensor rank $r=8$, with (6,4,3,2) tensor cores in each layer respectively. The model achieves an accuracy of 95.2 percent on digital hardware and 78.5 percent (MZI crossbar array) and 29.6 percent (Clements MZI mesh) respectively on TONNs. In Fig.\ref{fig3}a, we show model accuracy for a two-dimensional sweep of learning rate and batch size for the single-layer model when deployed on a TONN with Clements MZI  mesh MMUs. Each grid point shows the average for 50 different randomly sampled TONN chips. Compared to the learning rate $\eta=10^{-3}$ and batch size $N_\mathrm{batch,training} = 128$ employed during training in Fig.\ref{fig2}, we find that smaller batch sizes and larger learning rates lead to a significant increase in accuracy. For $\eta=10^{-2}$ and $N_\mathrm{batch,training}=64$, accuracy increases to 58.7 percent. In Fig.\ref{fig3}b, we show the same scan for TONNs using MZI crossbar array MMUs. We observe a similar behavior, where larger learning rates and smaller batch sizes result in improved accuracy. For $\eta=3\times 10^{-3}$ and $N_\mathrm{batch,training}=64$, accuracy increases to 92.4 percent. In Fig.\ref{fig3}c and d, we perform the same scans for the three-layer model and observe similar trends. For Clements MZI mesh MMUs in Fig.\ref{fig3}c, the best performance is attained for $\eta=10^{-2}$ and $N_\mathrm{batch,training}=64$ with an accuracy of 64 percent. For MZI crossbar array MMUs in Fig.\ref{fig3}d, the best performance is attained for $\eta=10^{-2}$ and $N_\mathrm{batch,training}=128$ with an accuracy of 91.1 percent. Moreover, we find that model accuracy for MZI crossbar array MMUs can achieve levels that are within just a few percentage points of digital hardware.

\subsection{Influence of hardware-aware fine tuning}

In addition to optimizing error-robustness of models through architectural choices and hyperparameter optimization, we also consider the effect of hardware-aware fine-tuning (HAFT). Here, we evaluate the effect of HAFT on the single-layer neural network from the previous section. The initial model with the optimized training hyperparameters in Fig.\ref{fig3} is fine-tuned using the approach described in section II.C using a separate validation set consisting of 20,000 MNIST images. Fig.\ref{fig4}a-d shows how each non-ideality individually affects test accuracy with and without using HAFT. For each data point, the average accuracy is computed from 50 randomly generated TONNs. For the model's performance without applying HAFT (dotted lines) for TONNs using Clements MZI mesh and MZI crossbar array MMUs, we find that the splitting ratio offset $|\mu_\kappa|$ has the largest effect on accuracy. At the simulation baseline value of $|\mu_\kappa|=0.02$ (denoted by dashed vertical line corresponding to the value in Tab.\ref{tab1}), accuracy decreases by $\sim$19 percentage points for Clements MZI mesh TONNs and by $\sim$3 percent for MZI crossbar array TONNs and will rapidly deteriorate for larger magnitudes of $|\mu_\kappa|$. Bit resolution $b$ and phase error $\sigma_\phi$ primarily affect Clements MZI mesh TONNs. At the simulation baseline values, accuracy degrades by $\sim$2 percentage points under phase errors and quantization respectively, and accuracy rapidly deteriorates for smaller bit resolutions and increased phase errors. In comparison, accuracy in Fig.\ref{fig4} of MZI crossbar array TONNs is almost unaffected by $b$ and $\sigma_\phi$. We also observe that the splitting error $\sigma_\kappa$ has the smallest effect with less than 1 percent accuracy degradation at the simulation baseline value. 

We compare the performance to HAFT, where the model is finetuned for each data point in Fig.\ref{fig4}a-d, using optimized learning rates and batch size of $\eta_\mathrm{HAFT}=10^{-3}$ and $N_\mathrm{batch,HAFT}=512$ for Clements MZI mesh TONNs, and $\eta_\mathrm{HAFT}=3\times10^{-4}$ and $N_\mathrm{batch,HAFT}=128$ for MZI crossbar array TONNs. We note that the overall test accuracy is improved by HAFT to 97.6 percent for Clements MZI mesh TONNs and 97.1 percent for MZI crossbar array TONNs without non-idealities. We also find that accuracy is significantly improved in the presence of all non-idealities. For MZI crossbar array TONNs with non-idealities corresponding to the simulation baseline values, accuracy drops by 0.5 percentage points for the splitting error and does not significantly deteriorate for the other non-idealities. For the maximal error magnitude in Fig.\ref{fig4}a-d, accuracy does not drop by more than 1.2 percent for the splitting error and by 1.5 percentage points for the splitting offset, while no statistically relevant drop in accuracy is observed for phase error and bit resolution. For Clements MZI mesh TONNs with simulation baseline values for the non-idealities, median accuracy drops at most by 6 percentage points for splitting offset errors and by 0.5 percentage points for the splitting error. Performance in Fig.\ref{fig4} is not affected by the quantization or the phase error. Overall, we find that HAFT can successfully mitigate non-idealities over a large magnitude of different hardware errors. For the entire range, accuracy after HAFT drops at most by 12 percentage points under splitting ratio offset, by 4 percentage points under splitting error and phase error respectively and by 1.5 percentage points under low bit resolution. Notably, while the results show that it is initially impractical to employ Clements MZI mesh TONNs for low bit resolutions and large splitting offsets, HAFT mitigates these errors to allow prediction with sufficient accuracy. Still, due to the overall worse performance of Clements MZI mesh TONNs, there is a significant difference in accuracy to digital hardware.

Additionally, we also consider the accuracy of HAFT under the joint effect of all non-idealities. Assuming literature-level magnitudes for all non-idealities, MZI crossbar array TONNs achieve a median test accuracy of 95.7 percent, whereas Clements MZI mesh TONNs achieve a median accuracy of 86.5 percent. For MZI crossbar array TONNs, accuracy is therefore within just 1.4 percentage points of digital hardware. Moreover, in Fig.\ref{fig4}e, we consider the generalization of models trained under HAFT for MZI crossbar array TONNs. Here, the model is trained at simulation baseline values for all non-idealities and evaluated at different levels for each non-ideality. For error magnitudes smaller than those used during finetuning, we find that test accuracy remains similar. For higher values, accuracy decrease to a minimum of $\sim$77 percent (compared to 35 percent without HAFT). Overall, we find that a model trained at specific levels for non-idealities is still general enough to be deployed on TONNs with differing magnitudes of non-idealities, avoiding the need for time-intensive retraining for each individual accelerator device.


\subsection{Simulated deployment for MNIST and Fashion-MNIST}

\begin{figure}[!t]
  \centering
  \includegraphics[width=\columnwidth]{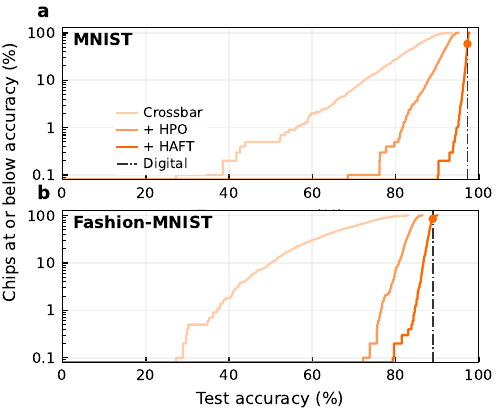}
  \caption{(a,b) Accuracy distribution when deploying models trained on MNIST (a) and fashion-MNIST (b) on 1000 simulated TONNs using MZI crossbar array MMUs. Accuracy is compared for the combined effect of using HAFT and training hyperparameter optimization (HPO) against models deployed on digital hardware (Digital).}
  \label{fig5}
\end{figure}

To evaluate the suitability of models trained in the previous sections for zero-touch deployment, we simulate deployment of the single-layer model ($N_\mathrm{layer}=1, r=8$) on 1000 randomly generated TONNs using MZI crossbar array MMUs. To evaluate the generalization of the model to TONNs with different magnitudes of non-idealities, $\sigma_\phi$, $\sigma_\kappa$ and $|\mu_\kappa|$ cover the range reported in literature in Tab.\ref{tab1}. Here, the values of $\sigma_\phi$, $\sigma_\kappa$ and $|\mu_\kappa|$ are initially sampled for each chip from normal distributions with a mean of the simulation baselines and standard deviations equal to one-sixth of the literature range given in Tab.\ref{tab1}. Samples outside these ranges are rejected and redrawn. The sampled values are then used to generate the non-idealities for each individual circuit component. In Fig.\ref{fig5}a, we show the cumulative distribution of how many percent of the simulated TONNs achieve a specific model accuracy. When employing hyperparameter optimization and HAFT, the TONNs achieve an accuracy between 90.1 and 97.7 percent with a median accuracy of 97.2 percent. Notably, 42 percent of TONNs achieve an accuracy at least at the same level as digital hardware, and 90 percent of TONNs achieve an accuracy within at least 0.9 percentage points. In addition, we also show distributions of the model without HAFT from section III.B and without training hyperparameter optimization from section III.A. When deploying the model without HAFT, median accuracy drops to 93.1 percent. Without optimized training hyperparameters, median accuracy further reduces to 66.6 percent, which highlights the necessity to combine different mitigation strategies. 
We perform the same analysis for an MLP trained on the Fashion-MNIST dataset in Fig.\ref{fig5}b. Here, we employ a model consisting of four hidden layers with a width of 512 neurons. Each layer is represented by tensor trains with 5 tensor cores with a uniform rank of $r_l=6$. The number of parameters is 7420, while a corresponding MLP without tensor train representation has around 1.3 million parameters. On digital hardware, the model achieves an accuracy of 88.9 percent, which is comparable to state-of-the-art performance for MLPs \cite{MUK24}. Fig.\ref{fig5}b shows the cumulative accuracy distributions for 1000 simulated TONNs using MZI crossbar array MMUs. When employing HAFT and optimizing training hyperparameters, TONNs achieve accuracies between 90 percent and 79.4 percent, with a median accuracy of 88.2 percent. Around 19 percent of TONNs achieve accuracy at least at the level of digital hardware (88.9 percent), whereas 90 percent of TONNs are within 2.3 percentage points of the accuracy of digital hardware. Median accuracy reduces to 83.6 percent without HAFT and further drops to 66.8 percent without hyperparameter optimization.

\section{Discussion}

Our results show that it is possible to achieve zero-touch deployment of large-scale MLPs on TONNs. By using a digital twin framework that models TONNs on the circuit level and includes non-idealities, it becomes possible to train robust AI models entirely on digital computers for MNIST and fashion-MNIST and to then directly deploy them on TONNs with almost no drop in accuracy. Such zero-touch deployment eliminates the need to employ accelerator devices as part of the training and thereby offers several key benefits. As it avoids calibration of AI models for each individual accelerator device, it becomes cost and time-effective to deploy models to large volumes of accelerators in a fully automated way. Moreover, conventional backpropagation-based training methods can be difficult to implement on photonic accelerator devices due to the complexity of measuring local gradients during the backwards pass \cite{BUC23}. While various works suggest using alternative gradient-free training methods \cite{MUR94, HUG18, MOU22, PAI23}, hardware-aware fine-tuning with a digital twin framework allows the use of established training methods and is compatible with existing machine learning frameworks. 

Crucially, our work indicates that achieving zero-touch deployment requires the combination of several strategies. We find that the architecture of the photonic MMU has a critical impact on achieved accuracy. While prior research on TONNs has been primarily focused on robustness of Clements MZI mesh architectures, our results show that MZI crossbar array architectures deliver significantly higher robustness. Moreover, our exploration of the design space of tensor train AI models links several architectural design parameters to robustness on TONNs. Similarly, optimizing learning rate and batch size appears to have a large influence on model robustness. Finally, we propose and demonstrate hardware-aware fine-tuning that exposes the model to a large distribution of non-idealities during training. This can mitigate non-idealities over a large range of error magnitudes and also provides generalization, such that models trained under specific conditions can be deployed on TONNs with differing properties. Compared to hardware-aware training, which can be time-intensive, fine-tuning offers the additional benefit of being less time and resource-intensive. While our study is focused on MLPs, our framework and our findings can similarly be applied to other neural network architectures that can be implemented with tensor train AI models, such as multimodal fusion models and convolutional neural networks \cite{MEN24,xiao_2025}. Moving forward, it will be important to verify whether hardware variations can similarly be mitigated for more complex models and datasets. Moreover, our framework can also be applied to other types of photonic MMUs not considered in this work. Various MMU architectures have recently been proposed to better mitigate the effect of hardware variations \cite{KOS26, HAM25, HAM22}. Such optimized MMUs are complementary to our framework in Fig.\ref{fig1}e and may help to further improve the zero-touch deployment capabilities of TONNs for complex AI workloads.

\section*{Acknowledgments}
We would like to thank Michael Hanselmann from Baden-W\"urttemberg Cooperative State University for helpful discussions. The authors would like to acknowledge funding from the European Union’s Horizon Europe research and innovation program project NEUROPULS (Grant Agreement No. 101070238) and from the Horizon Open project GATEPOST (Grant Agreement No. 101120938).


\bibliographystyle{IEEEtran}
\bibliography{bibliography}

\newpage
 
\vspace{11pt}


\vspace{11pt}

\vspace{-33pt}
\begin{IEEEbiographynophoto}{Anferney Walther}
received the B.S. in computer science with distinction from Baden-W\"urttemberg Cooperative State University in 2026, during which he worked as a corporate student at HPE Labs. He is currently pursuing the M.S. in Machine Learning at Carnegie Mellon University. His research interests include diffusion language models and world models.
\end{IEEEbiographynophoto}

\vspace{-33pt}
\begin{IEEEbiographynophoto}{Mat\v{e}j Hejda}
is a research scientist with HPE Labs with cross-disciplinary background spanning the fields of physics, photonics and nanoscience. His research focus is on photonics as a key enabling technology for the next generation of fast and efficient computing hardware. In particular, he is interested in development of AI accelerators and neuromorphic computing architectures using (programmable) integrated photonics.
\end{IEEEbiographynophoto}

\vspace{-33pt}
\begin{IEEEbiographynophoto}{Thomas Van Vaerenbergh}
received the Ph.D. degree in photonics from Ghent University, Belgium in 2014. Since 2014, he is a research scientist with HPE Labs. His main research interests include optical computing, accelerators for combinatorial optimization, and the modeling and design of passive silicon photonic devices, such as microring resonators and grating couplers.
\end{IEEEbiographynophoto}

\vspace{-33pt}
\begin{IEEEbiographynophoto}{Fabian B\"ohm}
received the Ph.D. degree in engineering sciences from Vrije Universiteit Brussel, Belgium in 2022. Since 2023, he is a research scientist with HPE Labs. His research spans various domains, including the development of integrated photonics and in-memory computing systems for solving problems in combinatorial optimization, artificial intelligence and communications applications.
\end{IEEEbiographynophoto}

\newpage

\section*{Supplementary materials}

\subsection*{Derivation of directional coupler variations as a function of coupling ratio}

The coupling ratio of an ideal directional coupler can be expressed as \cite{SAE24}

\begin{equation}
\kappa = \sin^2(\beta_c l) \equiv \sin^2(\theta) \ ,
\end{equation}

where $\theta$ denotes the angle determined by the coupling strength $\beta_c = \pi(n_\mathrm{eff,even}-n_\mathrm{eff,odd})/\lambda$ and the interaction length $l$. The coupling strength is determined by the effective refractive indices of the even $n_\mathrm{eff,even}$ and odd $n_\mathrm{eff,odd}$ supermodes in the optical waveguide and by the wavelength $\lambda$. Process variations during fabrication of directional couplers can manifest as changes in the interaction length or the effective refractive index, which results in variations of the angle $\delta_\theta$. Small variations $\delta_\theta \ll \theta$ lead to a change of the coupling ratio $\kappa'(\theta) = \kappa(\theta) + \delta_\kappa$, with $\delta_\kappa = \kappa(\theta + \delta_\theta) - \kappa(\theta)$. For a specific angle $\theta^*$, $\delta_\kappa$ can be linearly approximated as a function of $\delta_\theta$ as

\begin{align}
\delta_\kappa = \kappa(\theta^* + \delta_\theta) - \kappa(\theta^*) &\approx \frac{\partial \kappa}{\partial \theta}(\theta^*) \delta_\theta \\
&=2\sin(\theta^*)cos(\theta^*)\delta_\theta \\
&=2\sin(\theta^*)\sqrt{1-\sin^2(\theta^*)}\delta_\theta \\
&=2\sqrt{\kappa(\theta^*) \left(1 - \kappa(\theta^*)\right)}\delta_\theta \ .
\end{align}

For a 50:50 coupling ratio ($\kappa=\frac{1}{2}$), the coefficient $2\sqrt{\kappa(1-\kappa)}$ is equal to one, such that $\delta_\kappa \approx \delta_\theta$. We assume that variations in $\theta$ are primarily linked with process variations in $l$ and $\beta_c$ and are therefore independent of $\kappa$, such that $\delta_\theta$ can be approximated by the variations of the coupling ratio for $\kappa=\frac{1}{2}$. Assuming that these variations can be modeled as a Gaussian distribution with a mean $\mu_\kappa$ and a standard deviation $\sigma_\kappa$ \cite{XIN23}, $\kappa'$ can be approximated by

\begin{equation}
\kappa'(\kappa)= \kappa + 2 \sqrt{\kappa(1-\kappa)} \mathcal{N}(\pm \mu_\kappa,\sigma_\kappa^2) \ .
\end{equation}

\begin{figure*}[!t]
  \centering
  \includegraphics[width=\textwidth]{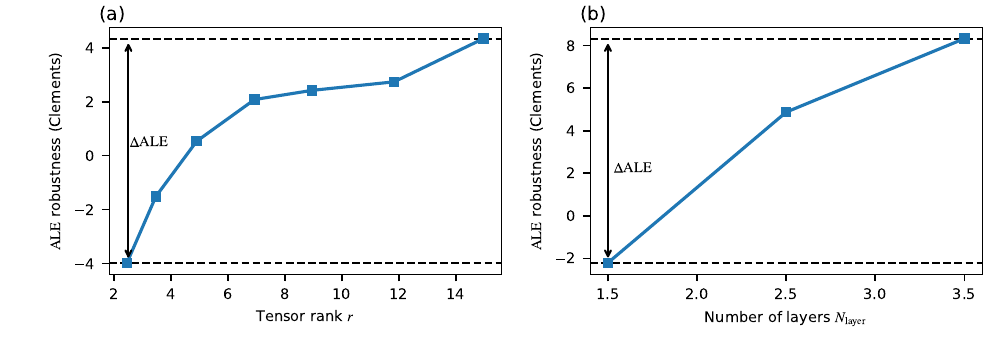} 
  \caption{ALE curves for Clements MZI mesh TONNs for the tensor rank (a) and the number of layers (b). $\Delta \mathrm{ALE}$ is computed from the difference between the maximum and minimum of the ALE curves. }
  \label{figS1}
\end{figure*}

\subsection*{Computation of change in accumulated local effects}

The accumulated local effect (ALE) describes how different parameters influence the predictions of machine learning models on average. It can isolate the effect of a single parameter by comparing model predictions within a small neighborhood of that parameter. For the TONN design space in Fig.\ref{fig2}c, we consider both the model accuracy and robustness. Model accuracy is measured by the accuracy when the model is deployed on digital hardware and robustness is measured by the difference in accuracy between deploying models on digital hardware and on TONNs. These metrics are expressed as a predictor function $f(\mathbf{x}^{(i)})$, which describes accuracy/robustness of model $i$ defined by a vector of architectural parameters $x^i = \{N_\mathrm{layer}, w_\mathrm{layer}, r, t_\mathrm{width}, t_\mathrm{t_\mathrm{r}}, ...\}$. When computing the ALE for the $j$th parameter, $f_j(\mathbf{x}^{(i)}; z)$ denotes the prediction of f when the $j$th parameter is set to $z$ while keeping all other parameters fixed. For the predictor functions, we use a random tree regressor model trained on the accuracy and the robustness of the 1200 models. The ALE for the $j$th parameter at the value $x$ is then computed as \cite{APL20}

\begin{equation}
\mathrm{ALE}_j(x) = \sum_{k=1}^{k_j(x)}\frac{1}{n_k} \sum_{i \in B_k} \left[ f_j(\mathbf{x}^{(i)}; z_k) - f_j(\mathbf{x}^{(i)};z_{k-1})  \right] \ .
\end{equation}

Here, the value range of the $j$th parameter is divided into discrete bins $B_k$ with a lower bound $z_{k-1}$ and an upper bound $z_k$. $f(x^{(i)}(z))$ is averaged over the $n_k$ models within the $k$th bin, where $f$ is evaluated at the lower and upper bound of the bin. Averages of bins are summed from the lowest bin up to the bin corresponding to the value $x$. We compute the ALE for all possible values of $x$ for each parameter, which results in ALE curves. These curves are zero-centered by subtracting the average of all points of the curve. Fig.\ref{figS1} shows exemplary zero-centered ALE curves for the robustness on MZI Clements meshes for the tensor rank $r$ (a) and the number of layers $N_\mathrm{layer}$ (b). Both curves are monotonically increasing, which indicates that higher values of these parameters result in a decreased robustness. For example, models with a rank of $r=16$ have a 3 percentage points larger difference in test accuracy from the model on digital hardware when compared to the average of all models. To evaluate the overall influence of a parameter, we consider the maximum change in ALE for the entire value range $\Delta \mathrm{ALE}$, which is computed by subtracting the maximum of the ALE curve from the minimum. Additionally, the sign of $\Delta \mathrm{ALE}$ is selected to indicate whether increasing a parameter leads to an improvement or a deterioration of the respective metric. For the robustness ALE curves in Fig.\ref{figS1}, a positive slope indicates an overall decrease in robustness. Hence, the sign of $\Delta \mathrm{ALE}$ is chosen opposite of the slope of the ALE curves. Conversely, for the accuracy $\Delta \mathrm{ALE}$, the sign is the same as the slope of the ALE curve.

\vfill

\end{document}